\documentclass[aps,prl,reprint,superscriptaddress,nofootinbib]{revtex4-2}
\usepackage{amsmath,amssymb}
\usepackage{graphicx}
\usepackage{booktabs}
\usepackage[colorlinks]{hyperref}

\begin{document}
\title{Heavy Axions from Enlarged Color with Reduced Higgs Tuning}

\author{Giacomo Cacciapaglia}
\email{cacciapa@lpthe.jussieu.fr}
\affiliation{Laboratoire de Physique Th\'eorique et Hautes \'Energies (LPTHE), UMR 7589, Sorbonne Universit\'e \& CNRS, 4 place Jussieu, 75252 Paris Cedex 05, France}

\author{Vigilante di Risi}
\email{dirisi.vigilante1998@ucas.ac.cn}
\affiliation{International Centre for Theoretical Physics Asia-Pacific (ICTP-AP), University of Chinese Academy of Sciences (UCAS), 100190 Beijing, China}
\affiliation{Taiji Laboratory for Gravitational Wave Universe (Beijing), University of Chinese Academy of Sciences (UCAS), Beijing 100049, China}

\author{Xu-Hui Jiang}
\email{jiangxuhui@ucas.ac.cn}
\affiliation{International Centre for Theoretical Physics Asia-Pacific (ICTP-AP), University of Chinese Academy of Sciences (UCAS), 100190 Beijing, China}
\affiliation{Taiji Laboratory for Gravitational Wave Universe (Beijing), University of Chinese Academy of Sciences (UCAS), Beijing 100049, China}

\author{Dan Lin}
\email{lindan24@mails.ucas.ac.cn}
\affiliation{International Centre for Theoretical Physics Asia-Pacific (ICTP-AP), University of Chinese Academy of Sciences (UCAS), 100190 Beijing, China}
\affiliation{Taiji Laboratory for Gravitational Wave Universe (Beijing), University of Chinese Academy of Sciences (UCAS), Beijing 100049, China}

\author{Teng Ma}
\email{mateng@ucas.ac.cn}
\affiliation{International Centre for Theoretical Physics Asia-Pacific (ICTP-AP), University of Chinese Academy of Sciences (UCAS), 100190 Beijing, China}
\affiliation{Taiji Laboratory for Gravitational Wave Universe (Beijing), University of Chinese Academy of Sciences (UCAS), Beijing 100049, China}

\begin{abstract}
Enlarged-color models can raise the axion mass through additional confining dynamics and alleviate the axion quality problem. In conventional realizations, however, a heavier axion requires greater Higgs fine-tuning because the hypercolor (HC) partners of heavy quarks inherit large Yukawa couplings. We propose a mechanism that weakens this correlation by mixing the HC partners with new vectorlike singlets. This mixing suppresses their Higgs couplings while leaving the HC axion potential largely unchanged. This mechanism can reduce Higgs fine-tuning by eight orders of magnitude relative to conventional enlarged-color models. Gauge symmetry aligns the QCD, HC, and small-instanton axion potentials at tree level and helps protect this alignment against radiative corrections. The estimated radiative correction to the strong CP angle lies well below the experimental bound. The accompanying pseudo-Nambu--Goldstone bosons can also evade collider bounds through large masses or suppressed couplings to Standard Model particles.
\end{abstract}
\maketitle

\textit{Introduction.---} The neutron electric dipole moment constrains the physical QCD vacuum angle to $|\bar\theta_{\rm QCD}|\lesssim10^{-10}$~\cite{Abel:2020NeutronEDM,Pospelov:2000ThetaEDM}. The Peccei--Quinn (PQ) mechanism~\cite{Peccei:1977hh,Peccei:1977ur} explains the smallness of this angle by introducing an axion that dynamically relaxes it to zero~\cite{Weinberg:1977ma,Wilczek:1977pj}. The small scale of the QCD axion potential is set by the topological susceptibility $\chi_{\rm QCD}=m_a^2f_a^2\simeq(75\,\mathrm{MeV})^4$~\cite{GrilliDiCortona:2015jxo}. Even a much smaller PQ-breaking contribution from quantum gravity can shift the axion minimum far enough to push $|\bar\theta_{\rm QCD}|$ above $10^{-10}$, spoiling the axion solution to the strong CP problem~\cite{Kamionkowski:1992mf,Holman:1992us,Barr:1992qq,Ghigna:1992iv,Dine:2022Quality}. This sensitivity to tiny perturbations is the axion quality problem. An additional potential aligned with QCD raises the axion mass~\cite{Tye:1981HeavyAxion,Holdom:1982Raising,Rubakov:1997HeavyAxion} and suppresses the shift induced by the PQ-breaking interaction~\cite{Fukuda:2015VisibleAxion,Hook:2020HighQuality}.

Generating this additional potential can require fine-tuning in the Higgs sector. In mirror models, a large mirror Higgs vacuum expectation value (VEV) raises the mirror quark thresholds and hence the mirror confinement scale~\cite{Berezhiani:2001MirrorAxion,Fukuda:2015VisibleAxion,Dunsky:2024MirrorAxion}. Asymmetric spontaneous breaking of the mirror symmetry can avoid tuning the hierarchy between the two electroweak scales~\cite{Cacciapaglia:2026mirror}.

Embedding QCD in a larger color group offers another way to enhance the axion potential~\cite{Dimopoulos:1979HeavyAxion}. Breaking the enlarged group can leave a second confining sector, hypercolor (HC)~\cite{Gherghetta:2016EnlargedColor,Gaillard:2018ColorUnified}. A generic challenge in enlarged-color models arises from the common origin of the Higgs Yukawa couplings of Standard Model (SM) quarks and their HC partners. When the partners remain light down to the confinement scale, the large top Yukawa coupling induces sizable mixing between the elementary Higgs and composite HC doublets~\cite{Valenti:2022tsc,Bedi:2025MasslessGrandColor}. The resulting correction to the Higgs mass squared grows quadratically with the confinement scale. The extra Higgs fine-tuning needed to raise the axion mass weakens the case for this approach to the quality problem. Large explicit partner masses suppress Higgs mixing; however, their CP phases can misalign the QCD and HC potentials~\cite{Gherghetta:2016EnlargedColor,Valenti:2022tsc}.

In this Letter, we exploit the SM Yukawa hierarchy to weaken the correlation between the axion mass and Higgs fine-tuning in enlarged-color models. The top partner dominates the Higgs mass correction, whereas the first generation sets the scale of the HC axion potential through the product of its small up- and down-type Yukawa couplings. Suppressing the Yukawa couplings of the second- and third-generation partners can therefore reduce Higgs fine-tuning with little effect on the HC axion potential.

\begin{figure}[t]
 \centering
 \includegraphics[width=\linewidth]{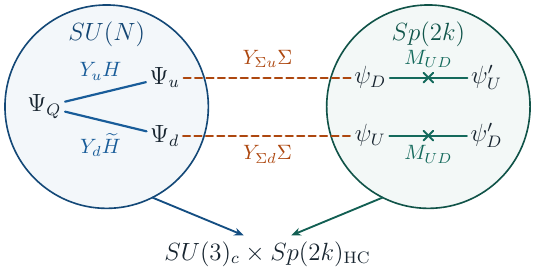}
 \caption{Two-site realization of the mixing mechanism. The Higgs couples fermions on the $SU(N)$ site. Dashed lines denote $\Sigma$ Yukawa couplings and crosses mark vectorlike masses [Eq.~\eqref{eq:theta}].}
 \label{fig:fermion-moose}
\end{figure}

To achieve this suppression while preserving the SM quark Yukawas, we introduce a second gauge group and vectorlike weak singlets charged under it. When the two groups break to QCD and a diagonal HC subgroup, the new singlets acquire the same HC charges as the weak-singlet partners and can mix with them. The weak-singlet partners with larger Yukawa couplings reside predominantly in heavy states that decouple before HC confinement. Since the new singlets have no direct Higgs coupling, the remaining light states couple to the Higgs only through their small overlap with the original partners. This suppression can reduce the tuning from Higgs mixing by nearly eight orders of magnitude. Figure~\ref{fig:fermion-moose} illustrates a two-site model that realizes this mechanism.

To eliminate the strong CP phase, we couple one axion to each gauge group. HC confinement gives mass to one linear combination, while small instantons of the second group lift the remaining flat direction~\cite{Agrawal:2017ksf}. We introduce the weak singlets in vectorlike pairs so that they admit gauge-invariant mass terms. These masses saturate the instanton zero modes directly, avoiding the light-quark Yukawa suppression found in product-group QCD models~\cite{Agrawal:2017ksf,Csaki:2019instanton}. Together, HC confinement and small instantons can therefore make both axions much heavier than the QCD axion. Increasing the rank of the gauge group can further raise both axion masses, substantially alleviating the axion quality problem. The gauge symmetries protect the tree-level alignment of the QCD, HC, and small-instanton potentials. Radiative misalignment from the allowed Yukawa interactions lies well below the strong CP bound.

\textit{Model.---}\label{sec:model}
We embed $SU(3)_c$ in $SU(N)$, with $N=2k+3$, and choose $Sp(2k)$ as the second gauge factor. In left-handed notation the multiplets $\Psi_u=(u_R^c,U_R^c)^T$, $\Psi_d=(d_R^c,D_R^c)^T$, and $\Psi_Q=(q_L,Q_L)^T$ contain the SM quarks and their HC partners, denoted by lowercase and uppercase letters, respectively. Each generation also contains two vectorlike pairs of weak singlets, $(\psi_U,\psi'_D)$ and $(\psi_D,\psi'_U)$, in the fundamental of $Sp(2k)$ and neutral under $SU(N)$. The bifundamental scalar $\Sigma$ couples $\Psi_u$ to $\psi_D$ and $\Psi_d$ to $\psi_U$. These interactions are shown in Fig.~\ref{fig:fermion-moose}.

\begin{table}[t]\small
\setlength{\tabcolsep}{4pt}
\renewcommand{\arraystretch}{1.65}
\centering
\begin{tabular}{cccccc}
\toprule
Field & $SU(N)$ & $Sp(2k)$ & $SU(2)_L$ & $U(1)_Y^\prime$ & $U(1)_X$ \\
\midrule
$\Psi_u$ & $\overline{N}$ & $1$ & $1$ & $-\frac{1}{2}-\frac{1}{2N}$ & $-1/N$ \\
$\Psi_d$ & $\overline{N}$ & $1$ & $1$ & $\frac{1}{2}-\frac{1}{2N}$  & $-1/N$ \\
$\Psi_Q$ & $N$ & $1$ & $2$ & $\frac{1}{2N}$ & $1/N$ \\
\addlinespace[4pt]
$L$ & $1$ & $1$ & $2$ & $-\frac{1}{2}$ & $-1$ \\
$e_R^c$ & $1$ & $1$ & $1$ & $1$ & $1$ \\
$\nu_R^c$ & $1$ & $1$ & $1$ & $0$ & $1$ \\
\addlinespace[4pt]
$\psi_U/\psi'_U$ & $1$ & $2k$ & $1$ & $-\frac{1}{2}$ & $\pm1/N$ \\
$\psi_D/\psi'_D$ & $1$ & $2k$ & $1$ & $\frac{1}{2}$ & $\pm1/N$ \\
\addlinespace[4pt]
$\Sigma$ & $N$ & $2k$ & $1$ & $\frac{1}{2N}$ & $0$ \\
$H$ & $1$ & $1$ & $2$ & $\frac{1}{2}$ & $0$ \\
\bottomrule
\end{tabular}
\caption{Gauge representations and charges. Each fermion occurs in three generations. The upper and lower signs give the $U(1)_X$ charges of the unprimed and primed fields, respectively.}
\label{tab: rep}
\end{table}

We gauge $U(1)_X$, the enlarged-color extension of baryon minus lepton number. When HC confines, the $U(1)_X$ gauge boson absorbs the otherwise massless Goldstone boson of HC baryon number. The $U(1)_X$ charges in Table~\ref{tab: rep} forbid Yukawa couplings of $\Sigma$ to the primed singlets, eliminating a potential source of relative CP phases. With one right-handed neutrino per generation, all gauge and mixed gravitational anomalies cancel. The numbers of weak doublets and $Sp(2k)$ fundamentals are both even~\cite{Witten:1982fp,Zhang:1988Global}.

Gauge invariance fixes the renormalizable Yukawa and mass terms in the quark and HC sectors. For simplicity, the up- and down-type singlets share a $3\times3$ mass matrix $M_{UD}$. Including the axion couplings, we obtain
\begin{equation}
\begin{aligned}
\mathcal L \supset{}&
 \sum_{i=1}^{2}\frac{g_i^2}{32\pi^2}
 \left(\theta_i+\frac{a_i}{f_{ai}}\right)
 G_i^{A\mu\nu}\widetilde G^A_{i\mu\nu}\\[2pt]
&-\bigl[\,Y_u\Psi_Q H\Psi_u + Y_d\Psi_Q\widetilde H\Psi_d\\
&\hspace{0.6em}{}+ Y_{\Sigma u}\Psi_u\Sigma\psi_D + Y_{\Sigma d}\Psi_d\Sigma\psi_U\\
&\hspace{0.6em}{}+ M_{UD}(\psi_U\psi'_D+\psi_D\psi'_U)
 + \mathrm{h.c.}\bigr],
\end{aligned}
\label{eq:theta}
\end{equation}
where $i=1,2$ label $SU(N)$ and $Sp(2k)$, respectively, $f_{ai}$ are the axion decay constants, and $\widetilde H=i\sigma_2 H^*$. The Higgs Yukawa matrices $Y_u$ and $Y_d$ are common to quarks and their HC partners.

The scalar $\Sigma$ breaks the enlarged color group to $SU(3)_c\times Sp(2k)_{\rm HC}$ through the VEV
\begin{equation}
 \langle\Sigma\rangle=v_\Sigma
 \begin{pmatrix}
  0_{3\times 2k}\\
  \mathbf{1}_{2k}
 \end{pmatrix}~.
 \label{eq:sigma-vev}
\end{equation}
The unbroken HC group is the diagonal subgroup of $Sp(2k)\subset SU(N)$ and the second gauge factor. Hypercharge is the combination of $Y'$ and a diagonal $SU(N)$ generator that leaves $\langle\Sigma\rangle$ invariant.

The $\Sigma$ VEV mixes only the weak singlets, leaving $Q_L$ as the sole HC doublet per generation. Before electroweak symmetry breaking, $\psi_D$ forms a Dirac mass with the combination $v_\Sigma Y_{\Sigma u}^{T}U_R^c+M_{UD}\psi'_U$, and $\psi_U$ with $v_\Sigma Y_{\Sigma d}^{T}D_R^c+M_{UD}\psi'_D$. The orthogonal combinations $\chi_u$ and $\chi_d$ remain massless.

Since the new singlets have no direct Higgs coupling, the light and heavy mass eigenstates $\chi_q$ and $\chi_q^H$ couple to the Higgs only through their $U_R^c$ or $D_R^c$ components. Their Yukawa matrices are
\begin{equation}
 \lambda_q=Y_q S_q~,\qquad \lambda_q^H=Y_q C_q~,\qquad q=u,d~.
 \label{eq:flavormatching}
\end{equation}
Here $S_q$ and $C_q$ are the $3\times3$ blocks of the unitary change of basis that project the original HC singlets onto the light and heavy mass eigenstates, respectively.

For diagonal $Y_{\Sigma u}$, $Y_{\Sigma d}$, and $M_{UD}$, the light-state overlap is $(S_q)_{ii}=[1+|(Y_{\Sigma q})_{ii}v_\Sigma/(M_{UD})_{ii}|^2]^{-1/2}$. For $(S_q)_{ii}\ll 1$, the light singlet of generation $i$ is predominantly a primed fermion and couples only weakly to the Higgs. The generation dependence of $(S_q)_{ii}$ allows us to suppress the top-partner Yukawa while keeping the first-generation HC Yukawas nearly intact and the SM quark Yukawas unchanged.

\textit{Decoupling Higgs fine-tuning from the axion~potential.---}\label{sec:confinement}
Even for small $M_{UD}$, the $\Sigma$ VEV can give the heavy singlets masses well above the HC confinement scale $\Lambda_{\rm HC}$. The remaining fields $Q_L$, $\chi_u$, and $\chi_d$ form six Dirac flavors in total. Their condensate breaks $SU(12)$ to $Sp(12)$~\cite{KOSOWER1984215}. Among the resulting Goldstone bosons are electroweak doublets composed of $Q_L$ and $\chi_{u,d}$. Electroweak gauge interactions generate positive squared masses for these doublets~\cite{Peskin:1980gc,Preskill:1981Alignment}.

The HC Yukawa couplings in Eq.~\eqref{eq:flavormatching} mix the elementary Higgs with these composite doublets. We neglect intergenerational mixing and assume that the up- and down-type couplings in each generation mix the Higgs with the same doublet and interfere constructively. The mixing entry in the mass-squared matrix then scales as $(\lambda_{u,i}+\lambda_{d,i})f^2$ for generation $i$, where $f$ is the Goldstone decay constant.

Integrating out a composite doublet gives a negative correction to the coefficient of $H^\dagger H$. Its magnitude is the squared modulus of the mixing entry divided by the doublet mass squared. Since the doublet masses scale with $f$, the correction grows quadratically with the confinement scale $\Lambda_{\rm HC}\simeq4\pi f/\sqrt N$. Reproducing the electroweak scale then requires an increasingly precise cancellation against the bare Higgs mass term.

\begingroup
\interlinepenalty=10000
We quantify the tuning by normalizing the magnitude of the total correction to half the square of the observed Higgs mass, $m_h^2/2$~\cite{Barbieri:1988Sensitivity,Kolda:2000Higgs,Papucci:2011NaturalSUSY}. For a common composite doublet mass, we obtain
\begin{equation}
 \Delta_{\rm mix}=\frac{2C_{\rm mix}f^2}{m_h^2}
 \sum_{i=1}^3(\lambda_{u,i}+\lambda_{d,i})^2~.
 \label{eq: deltamix}
\end{equation}
\endgroup
Here $C_{\rm mix}>0$ is the dimensionless matching coefficient for elementary--composite Higgs mixing. Without singlet mixing, the top partner inherits the SM top Yukawa and shifts the Higgs mass parameter by $-C_{\rm mix}y_t^2 f^2$. Singlet mixing suppresses this contribution by a factor of $(S_u)_{33}^2$ without changing $y_t$.

Remarkably, this suppression can leave the HC axion potential largely unchanged. A chiral rotation transfers the axion-dependent HC vacuum angle to the phases of the HC Yukawa couplings. After confinement, Higgs exchange between an up-type and a down-type vertex thus generates an axion-dependent vacuum energy~\cite{Cacciapaglia:HCCompanion}. With the axion phase factored out, each generation enters through the product $p_i=\lambda_{u,i}\lambda_{d,i}$. The resulting HC topological susceptibility is
\begin{equation}
 \chi_{\rm HC}=\frac{2|c_{ud}|}{N}f^4\left(\sum_{i=1}^3p_i^{-1}\right)^{-1}~,
 \label{eq: chi_tc}
\end{equation}
where $c_{ud}$ is the dimensionless matching coefficient for the Higgs-exchange contribution to the HC potential. For $p_1\ll p_2,p_3$, the first generation controls $\chi_{\rm HC}$. Suppressing the larger Yukawas can thus reduce Higgs fine-tuning with little effect on the confinement-induced axion mass.

\begin{figure}[tb]
 \centering
 \includegraphics[width=\linewidth]{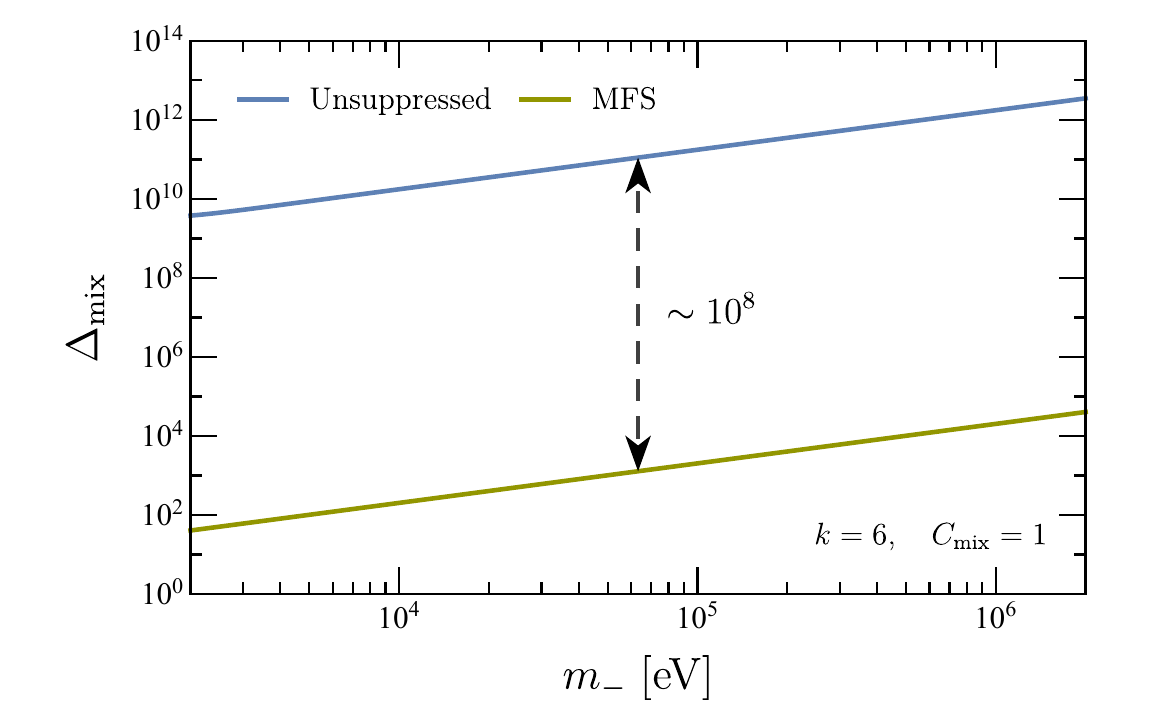}
\caption{Higgs tuning $\Delta_{\rm mix}$ versus the lighter axion mass $m_-$ in the MFS benchmark. Both models use the SM Yukawa couplings of Ref.~\cite{ParticleDataGroup:2026mpi}, $f_a=10^{14}\,\mathrm{GeV}$, $N=15$, $C_{\rm mix}=1$ and $c_{ud}=-1$. In MFS, we take $M_{UD}/v_\Sigma=\operatorname{diag}(10,10^{-3},10^{-5})$, $Y_{\Sigma u}=\operatorname{diag}(0.1,0.2,0.5)$ and $Y_{\Sigma d}=\operatorname{diag}(0.1,0.02,0.015)$.} ~\label{fig:benchmark}
\end{figure}

In our multiflavor-suppressed (MFS) benchmark, singlet mixing reduces the second- and third-generation HC Yukawa couplings to the level of the first generation. The large reduction in $\Delta_{\rm mix}$ reflects the squared hierarchy $(y_t/y_u)^2$ between the top and up quark Yukawa couplings. Compared with the original enlarged-color model with unsuppressed partner Yukawas~\cite{Valenti:2022tsc}, the MFS benchmark reduces $\Delta_{\rm mix}$ by nearly eight orders of magnitude (Fig.~\ref{fig:benchmark}) while leaving the HC axion potential largely unchanged.

\textit{Strong CP alignment.---}\label{sec:phases}
The axion potential receives contributions from QCD, HC confinement, and small instantons. With only two axions, a common CP-conserving minimum requires a relation among the three physical vacuum angles. We show that this relation holds at tree level for the most general renormalizable Yukawa couplings allowed by gauge symmetry.

QCD inherits the $SU(N)$ vacuum angle and axion coupling. An anomalous chiral rotation removes the phase of the quark mass determinant~\cite{Fujikawa:1979ay}. In our left-handed convention, the physical QCD vacuum angle is
\begin{equation}
 \bar\theta_{\rm QCD}=\theta_1+\frac{a_1}{f_{a1}}-\arg\det(Y_uY_d)~.
 \label{eq:bartheta-qcd}
\end{equation}
For a unit $Sp(2k)$ instanton, saturating the zero modes of the three up-type singlet pairs yields $\det M_{UD}$~\cite{tHooft:1976snw}. The three down-type pairs contribute the same factor, giving the physical small-instanton angle
\begin{equation}
 \bar\theta_{\rm SI}=\theta_2+\frac{a_2}{f_{a2}}-2\arg\det M_{UD}~.
 \label{eq:bartheta-si}
\end{equation}

As the diagonal subgroup, HC inherits the sum of the two axion-dependent gauge angles. We now show that this relation also holds for the physical vacuum angles, irrespective of the phases in the singlet mixing matrices.

The enlarged gauge symmetry forbids a direct Higgs Yukawa coupling between $Q_L$ and the primed singlets. After electroweak symmetry breaking, the HC mass matrices for $q=u,d$ therefore take the block triangular form
\[
 \mathcal M_q^{\psi}=
 \begin{pmatrix}
 m_q & 0\\
 v_\Sigma Y_{\Sigma q}^{T} & M_{UD}
 \end{pmatrix},
 \qquad m_q=\frac{v_{\rm EW}}{\sqrt{2}}Y_q~.
\]
In the up sector, the row and column bases are $(Q_L^u,\psi_D)$ and $(U_R^c,\psi'_U)$, respectively. Interchanging $u\leftrightarrow d$ and $U\leftrightarrow D$ gives the down-sector bases.

Since $Y_{\Sigma q}$ enters only the lower-left block, $\det\mathcal M_q^{\psi}=\det m_q\det M_{UD}$ is independent of the mixing phases. The quarks and their HC partners share the same Yukawa matrices, so $\det(m_um_d)$ reproduces the quark mass phase in $\bar\theta_{\rm QCD}$. The remaining factor $(\det M_{UD})^2$ gives exactly the singlet mass phase in $\bar\theta_{\rm SI}$. Hence, at tree level,
\begin{equation}
 \bar\theta_{\rm HC}=\bar\theta_{\rm QCD}+\bar\theta_{\rm SI}~.
 \label{eq:phasealignment}
\end{equation}
The two axions therefore minimize all three potentials simultaneously by setting $\bar\theta_{\rm QCD}=\bar\theta_{\rm SI}=0$.

\textit{Radiative stability.---}\label{sec:loopcorrections}
At tree level, the Yukawa matrices affect the vacuum angles only through the phase of the quark mass determinant. At loop level, other physical CP phases in the Yukawa sector can enter the mass determinants and spoil the alignment in Eq.~\eqref{eq:phasealignment}. We count the Yukawa factors in the leading CP-odd flavor invariants to identify the lowest possible loop order and estimate the resulting misalignment $\delta\theta$~\cite{EllisGaillard1979,KhriplovichVainshtein1994}.

Both light and heavy singlets couple to $Q_L$ through the Higgs. Hence $A_K=\lambda_u\lambda_u^\dagger$, $A_H=\lambda_u^H\lambda_u^{H\dagger}$ and their down-type counterparts $B_K$, $B_H$ act in the same flavor space of $Q_L$. Products of two Hermitian matrices have real traces. With only $A_K$ and $B_K$, cubic traces are also real because one matrix must repeat. The heavy bilinear $A_H$ supplies a third matrix, allowing the CP-odd invariant $\operatorname{Im}\operatorname{Tr}(A_KB_KA_H)$.

We estimate the heavy-singlet threshold correction $\delta\theta_{\rm th}$ following the power counting of Ref.~\cite{ValentiVecchi2021}. The matching coefficient is analytic in the light masses, so we neglect them in propagators at leading power. All six Yukawa factors in the invariant then come from vertices, at most two per loop. The correction thus requires at least three loops.

Unitarity of the singlet rotation gives $A_H=A-A_K$, where $A=Y_uY_u^\dagger$. The term with two $A_K$ factors is real, leaving $\operatorname{Im}\operatorname{Tr}(A_KB_KA)$. In the basis where $A$ is diagonal, only off-diagonal elements of $A_K$ and $B_K$ contribute. Unitarity bounds them by $y_t y_c$ and $y_b^2$, respectively. Taking order-one mixing and CP-phase factors, we conservatively estimate $|\delta\theta_{\rm th}|\lesssim y_t^3y_b^2y_c/(4\pi)^6\sim10^{-12}$.

Below the heavy thresholds, we estimate how Yukawa running shifts the physical vacuum angles. SM quarks and light HC fermions have independent flavor symmetries. Flavor traces therefore involve only $A$ and $B=Y_dY_d^\dagger$ in QCD or $A_K$ and $B_K$ in HC. The leading CP-odd invariants thus have the Jarlskog form~\cite{Jarlskog:1985Invariant}, e.g., $\operatorname{Im}\operatorname{Tr}(A^2B^2AB)$ for quarks. The twelve Yukawa factors require at least six loops, giving the conservative estimate $|\delta\theta_{\rm RG}|\lesssim\mathcal{O}(10^{-13})$. Both estimates lie below the strong CP bound.

\begin{figure}[tb]
 \centering
 \includegraphics[width=\linewidth]{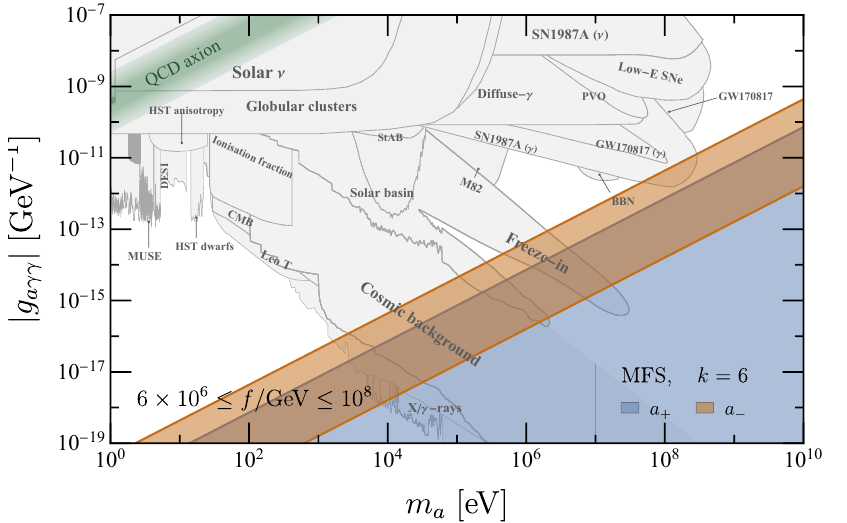}
 \caption{Photon couplings of the heavier axion $a_+$ (blue) and the lighter axion $a_-$ (orange) in the MFS benchmark. For $6\times10^6\leq f/\mathrm{GeV}\leq10^8$ and $f_a\geq f$, each parameter pair gives one point in each band. We evaluate the small-instanton contribution with $v_\Sigma=10^{14}\,\mathrm{GeV}$ and the mass ratios of Fig.~\ref{fig:benchmark}. The constraints are adapted from Ref.~\cite{OHare:AxionLimits} and retain the assumptions of the source analyses.}

 \label{fig:photon-bands}
\end{figure}

\textit{Axion mass spectrum and the quality problem.---}\label{subsec:heavy-spectrum}\label{sec:instanton}
For equal decay constants $f_{a1}=f_{a2}\equiv f_a$, Eqs.~\eqref{eq:bartheta-qcd}--\eqref{eq:phasealignment} show that the HC potential depends only on $a_1+a_2$, while small $Sp(2k)$ instantons generate a potential for $a_2$ alone and thus lift the remaining flat direction. Both axions are much heavier than the QCD axion at the same $f_a$ when the HC and small-instanton topological susceptibilities $\chi_{\rm HC}$ and $\chi_{\rm SI}$ far exceed $\chi_{\rm QCD}$.

Vectorlike singlet masses saturate the instanton zero modes, avoiding the light-quark Yukawa suppression that arises in the quark sector of product-group QCD models~\cite{Agrawal:2017ksf,Csaki:2019instanton}. Small instantons can therefore provide the dominant contribution to the axion potential. For perturbative $Sp(2k)$ coupling and dominant instanton sizes of order $v_\Sigma^{-1}$, the dilute instanton gas approximation gives~\cite{Flynn:1987SmallInstantons,Csaki:2023ziz,Cacciapaglia:HCCompanion}
\begin{equation}
 \chi_{\rm SI}\propto v_\Sigma^4
 \left(\frac{2\pi}{\alpha_2}\right)^{2(k+1)}
 e^{-2\pi/\alpha_2}
 \prod_{M_i<v_\Sigma}\left(\frac{M_i}{v_\Sigma}\right)^2~,
 \label{eq:si-generalnda}
\end{equation}
where $\alpha_2=g_2^2(v_\Sigma)/(4\pi)$ is the $Sp(2k)$ coupling and $M_i$ are the singular values of $M_{UD}$. The up- and down-type singlets each contribute one factor of $M_i/v_\Sigma$.

The same $Sp(2k)$ coupling controls the HC confinement scale. One-loop running and matching at $v_\Sigma$ therefore fix $\alpha_2$ for a given $f$~\cite{Cacciapaglia:HCCompanion}. For the MFS benchmark in Fig.~\ref{fig:photon-bands}, small instantons dominate the heavier axion mass over the scanned range $0.072\lesssim\alpha_2(v_\Sigma)\lesssim0.24$.

In this regime, small instantons hold $a_2$ near its minimum, so HC confinement suppresses the shift in $\bar\theta_{\rm QCD}$ from explicit PQ breaking. Applying the standard estimate for Planck-suppressed operators~\cite{Kamionkowski:1992mf,Holman:1992us} to a dimension-$d$ operator with an order-one coefficient and a generic CP phase gives
$|\delta\bar\theta_{\rm QCD}|\sim (f_a^4/\chi_{\rm HC})(f_a/M_{\rm Pl})^{d-4}$,
where $M_{\rm Pl}$ is the Planck scale. At $f=10^8\,\mathrm{GeV}$ and $f_a=10^9\,\mathrm{GeV}$, the strong CP bound requires $d\geq7$ in MFS, compared with $d\geq10$ for the conventional QCD axion. Increasing $k$ can raise both axion masses and relax the lower bound on $d$, while singlet mixing mitigates the associated Higgs fine-tuning.

\textit{Phenomenology.---} The $SU(N)$ component of hypercharge couples $a_1$ directly to photons. The anomalous pNGB $\eta'$ couples $a_1+a_2$ to photons through its electromagnetic anomaly. Assuming no additional electroweak PQ anomalies, we integrate out $\eta'$ to obtain
\begin{equation}
 \mathcal L_{\gamma\gamma}=\frac{\alpha}{8\pi f_a}\left[\frac{k}{3N}a_1-k(a_1+a_2)\right]
 F_{\mu\nu}\widetilde F^{\mu\nu}~,
 \label{eq:photon-local}
\end{equation}
where $\alpha$ is the electromagnetic fine-structure constant.

Figure~\ref{fig:photon-bands} shows the axion--photon couplings from a scan over $f$ and the common axion decay constant. The heavier axion spans a broader band because $\chi_{\rm SI}$ varies more steeply with $f$ than $\chi_{\rm HC}$. Both bands overlap with cosmological constraints, including the cosmic-background~\cite{PorrasBedmar:2024CosmicBackground} and freeze-in~\cite{Langhoff:2022bij} bounds. Near the lower end of the $f$ range, the SN1987A photon-decay bound~\cite{Muller:2023SNDecay} also excludes part of the lighter axion band around 100 MeV. This overlap shrinks as $f$ increases and disappears by the upper end of the scan.

Among the HC Goldstone bosons, the doublets, triplets and charged singlets acquire masses of order $f$ from gauge loops. For sufficiently large $f$, these modes lie beyond LHC reach. The suppressed HC Yukawas, however, keep the 13 physical neutral singlets $s_i$ light. Their masses range from 0.14 to 20~GeV at $f=10^6\,\mathrm{GeV}$~\cite{Cacciapaglia:HCCompanion}. Integrating out the composite doublets generates a Higgs portal for the neutral singlets. The linear coupling vanishes, while the quadratic coupling is suppressed by $m_{s_i}^2/f^2$. Although all 13 Higgs decay channels into pairs of identical singlets are open, their combined branching fraction is only of order $10^{-13}$. The kinetic terms of the composite doublets also induce derivative couplings between the singlets and the Higgs current. The resulting pseudoscalar couplings to SM quarks are quadratic in the HC Yukawas and further suppressed by $m_q/f$. As $f$ increases, these couplings weaken and the Higgs decay channels close successively. Collider constraints from both processes are thus negligible.

\textit{Conclusions.---} In conventional enlarged-color models, raising the confinement scale increases both the axion mass and Higgs fine-tuning. Yet the top partner dominates the Higgs mass correction, whereas the first generation controls the HC axion potential. Mixing the second- and third-generation HC partners with vectorlike weak singlets can thus largely decouple the axion mass from Higgs fine-tuning.

HC confinement and the small-instanton potential, unsuppressed by light-quark Yukawas, can make both axions heavy while gauge symmetry protects the tree-level alignment of all three potentials. We estimate that radiative misalignment from Higgs Yukawa interactions remains safely below the strong CP bound.

In our benchmark, the small HC Yukawas that keep the neutral singlet pNGBs light also suppress their couplings to the Higgs and SM quarks, placing both production channels beyond the reach of current collider searches. If stable on cosmological timescales, the lightest singlet could constitute dark matter. We leave a detailed study of its phenomenology to future work.

\begin{acknowledgments}

\textit{Acknowledgments.---} V.d.R. acknowledges support from the National Natural Science Foundation of China (NSFC) under grant No.~12547104 and grant No.~12347103. X.J. and D.L. were supported by the National Natural Science Foundation of China (NSFC) under Grant No.~12547104. T.M. acknowledges partial support from the Chinese Academy of Sciences Pioneer Initiative ``Talent Introduction Plan'' (grant No.~E4ER6601A2), the Fundamental Research Funds for the Central Universities (grant No.~E4EQ6602X2), and the National Natural Science Foundation of China (grant No.~E514660101).
\end{acknowledgments}

\bibliography{LetterRef}

\begin{thebibliography}{49}%
\makeatletter
\providecommand \@ifxundefined [1]{%
 \@ifx{#1\undefined}
}%
\providecommand \@ifnum [1]{%
 \ifnum #1\expandafter \@firstoftwo
 \else \expandafter \@secondoftwo
 \fi
}%
\providecommand \@ifx [1]{%
 \ifx #1\expandafter \@firstoftwo
 \else \expandafter \@secondoftwo
 \fi
}%
\providecommand \natexlab [1]{#1}%
\providecommand \enquote  [1]{``#1''}%
\providecommand \bibnamefont  [1]{#1}%
\providecommand \bibfnamefont [1]{#1}%
\providecommand \citenamefont [1]{#1}%
\providecommand \href@noop [0]{\@secondoftwo}%
\providecommand \href [0]{\begingroup \@sanitize@url \@href}%
\providecommand \@href[1]{\@@startlink{#1}\@@href}%
\providecommand \@@href[1]{\endgroup#1\@@endlink}%
\providecommand \@sanitize@url [0]{\catcode `\\12\catcode `\$12\catcode
  `\&12\catcode `\#12\catcode `\^12\catcode `\_12\catcode `\%12\relax}%
\providecommand \@@startlink[1]{}%
\providecommand \@@endlink[0]{}%
\providecommand \url  [0]{\begingroup\@sanitize@url \@url }%
\providecommand \@url [1]{\endgroup\@href {#1}{\urlprefix }}%
\providecommand \urlprefix  [0]{URL }%
\providecommand \Eprint [0]{\href }%
\providecommand \doibase [0]{https://doi.org/}%
\providecommand \selectlanguage [0]{\@gobble}%
\providecommand \bibinfo  [0]{\@secondoftwo}%
\providecommand \bibfield  [0]{\@secondoftwo}%
\providecommand \translation [1]{[#1]}%
\providecommand \BibitemOpen [0]{}%
\providecommand \bibitemStop [0]{}%
\providecommand \bibitemNoStop [0]{.\EOS\space}%
\providecommand \EOS [0]{\spacefactor3000\relax}%
\providecommand \BibitemShut  [1]{\csname bibitem#1\endcsname}%
\let\auto@bib@innerbib\@empty
\bibitem [{\citenamefont {Abel}\ \emph {et~al.}(2020)\citenamefont {Abel} \emph
  {et~al.}}]{Abel:2020NeutronEDM}%
  \BibitemOpen
  \bibfield  {author} {\bibinfo {author} {\bibfnamefont {C.}~\bibnamefont
  {Abel}} \emph {et~al.},\ }\bibfield  {title} {\bibinfo {title} {{Measurement
  of the Permanent Electric Dipole Moment of the Neutron}},\ }\href
  {https://doi.org/10.1103/PhysRevLett.124.081803} {\bibfield  {journal}
  {\bibinfo  {journal} {Phys. Rev. Lett.}\ }\textbf {\bibinfo {volume} {124}},\
  \bibinfo {pages} {081803} (\bibinfo {year} {2020})},\ \Eprint
  {https://arxiv.org/abs/2001.11966} {arXiv:2001.11966 [hep-ex]} \BibitemShut
  {NoStop}%
\bibitem [{\citenamefont {Pospelov}\ and\ \citenamefont
  {Ritz}(2000)}]{Pospelov:2000ThetaEDM}%
  \BibitemOpen
  \bibfield  {author} {\bibinfo {author} {\bibfnamefont {M.}~\bibnamefont
  {Pospelov}}\ and\ \bibinfo {author} {\bibfnamefont {A.}~\bibnamefont
  {Ritz}},\ }\bibfield  {title} {\bibinfo {title} {{Theta vacua, QCD sum rules,
  and the neutron electric dipole moment}},\ }\href
  {https://doi.org/10.1016/S0550-3213(99)00817-2} {\bibfield  {journal}
  {\bibinfo  {journal} {Nucl. Phys. B}\ }\textbf {\bibinfo {volume} {573}},\
  \bibinfo {pages} {177} (\bibinfo {year} {2000})},\ \Eprint
  {https://arxiv.org/abs/hep-ph/9908508} {arXiv:hep-ph/9908508} \BibitemShut
  {NoStop}%
\bibitem [{\citenamefont {Peccei}\ and\ \citenamefont
  {Quinn}(1977{\natexlab{a}})}]{Peccei:1977hh}%
  \BibitemOpen
  \bibfield  {author} {\bibinfo {author} {\bibfnamefont {R.~D.}\ \bibnamefont
  {Peccei}}\ and\ \bibinfo {author} {\bibfnamefont {H.~R.}\ \bibnamefont
  {Quinn}},\ }\bibfield  {title} {\bibinfo {title} {{CP Conservation in the
  Presence of Pseudoparticles}},\ }\href
  {https://doi.org/10.1103/PhysRevLett.38.1440} {\bibfield  {journal} {\bibinfo
   {journal} {Phys. Rev. Lett.}\ }\textbf {\bibinfo {volume} {38}},\ \bibinfo
  {pages} {1440} (\bibinfo {year} {1977}{\natexlab{a}})}\BibitemShut {NoStop}%
\bibitem [{\citenamefont {Peccei}\ and\ \citenamefont
  {Quinn}(1977{\natexlab{b}})}]{Peccei:1977ur}%
  \BibitemOpen
  \bibfield  {author} {\bibinfo {author} {\bibfnamefont {R.~D.}\ \bibnamefont
  {Peccei}}\ and\ \bibinfo {author} {\bibfnamefont {H.~R.}\ \bibnamefont
  {Quinn}},\ }\bibfield  {title} {\bibinfo {title} {{Constraints Imposed by CP
  Conservation in the Presence of Pseudoparticles}},\ }\href
  {https://doi.org/10.1103/PhysRevD.16.1791} {\bibfield  {journal} {\bibinfo
  {journal} {Phys. Rev. D}\ }\textbf {\bibinfo {volume} {16}},\ \bibinfo
  {pages} {1791} (\bibinfo {year} {1977}{\natexlab{b}})}\BibitemShut {NoStop}%
\bibitem [{\citenamefont {Weinberg}(1978)}]{Weinberg:1977ma}%
  \BibitemOpen
  \bibfield  {author} {\bibinfo {author} {\bibfnamefont {S.}~\bibnamefont
  {Weinberg}},\ }\bibfield  {title} {\bibinfo {title} {{A New Light Boson?}},\
  }\href {https://doi.org/10.1103/PhysRevLett.40.223} {\bibfield  {journal}
  {\bibinfo  {journal} {Phys. Rev. Lett.}\ }\textbf {\bibinfo {volume} {40}},\
  \bibinfo {pages} {223} (\bibinfo {year} {1978})}\BibitemShut {NoStop}%
\bibitem [{\citenamefont {Wilczek}(1978)}]{Wilczek:1977pj}%
  \BibitemOpen
  \bibfield  {author} {\bibinfo {author} {\bibfnamefont {F.}~\bibnamefont
  {Wilczek}},\ }\bibfield  {title} {\bibinfo {title} {{Problem of Strong $P$
  and $T$ Invariance in the Presence of Instantons}},\ }\href
  {https://doi.org/10.1103/PhysRevLett.40.279} {\bibfield  {journal} {\bibinfo
  {journal} {Phys. Rev. Lett.}\ }\textbf {\bibinfo {volume} {40}},\ \bibinfo
  {pages} {279} (\bibinfo {year} {1978})}\BibitemShut {NoStop}%
\bibitem [{\citenamefont {Grilli~di Cortona}\ \emph {et~al.}(2016)\citenamefont
  {Grilli~di Cortona}, \citenamefont {Hardy}, \citenamefont {Pardo~Vega},\ and\
  \citenamefont {Villadoro}}]{GrilliDiCortona:2015jxo}%
  \BibitemOpen
  \bibfield  {author} {\bibinfo {author} {\bibfnamefont {G.}~\bibnamefont
  {Grilli~di Cortona}}, \bibinfo {author} {\bibfnamefont {E.}~\bibnamefont
  {Hardy}}, \bibinfo {author} {\bibfnamefont {J.}~\bibnamefont {Pardo~Vega}},\
  and\ \bibinfo {author} {\bibfnamefont {G.}~\bibnamefont {Villadoro}},\
  }\bibfield  {title} {\bibinfo {title} {The {QCD} axion, precisely},\ }\href
  {https://doi.org/10.1007/JHEP01(2016)034} {\bibfield  {journal} {\bibinfo
  {journal} {JHEP}\ }\textbf {\bibinfo {volume} {2016}}\bibfield  {number}
  {\bibinfo  {number} { (01)},\ \bibinfo {pages} {034}},\ }\Eprint
  {https://arxiv.org/abs/1511.02867} {arXiv:1511.02867 [hep-ph]} \BibitemShut
  {NoStop}%
\bibitem [{\citenamefont {Kamionkowski}\ and\ \citenamefont
  {March-Russell}(1992)}]{Kamionkowski:1992mf}%
  \BibitemOpen
  \bibfield  {author} {\bibinfo {author} {\bibfnamefont {M.}~\bibnamefont
  {Kamionkowski}}\ and\ \bibinfo {author} {\bibfnamefont {J.}~\bibnamefont
  {March-Russell}},\ }\bibfield  {title} {\bibinfo {title} {{Planck scale
  physics and the Peccei-Quinn mechanism}},\ }\href
  {https://doi.org/10.1016/0370-2693(92)90492-M} {\bibfield  {journal}
  {\bibinfo  {journal} {Phys. Lett. B}\ }\textbf {\bibinfo {volume} {282}},\
  \bibinfo {pages} {137} (\bibinfo {year} {1992})},\ \Eprint
  {https://arxiv.org/abs/hep-th/9202003} {arXiv:hep-th/9202003} \BibitemShut
  {NoStop}%
\bibitem [{\citenamefont {Holman}\ \emph {et~al.}(1992)\citenamefont {Holman},
  \citenamefont {Hsu}, \citenamefont {Kephart}, \citenamefont {Kolb},
  \citenamefont {Watkins},\ and\ \citenamefont {Widrow}}]{Holman:1992us}%
  \BibitemOpen
  \bibfield  {author} {\bibinfo {author} {\bibfnamefont {R.}~\bibnamefont
  {Holman}}, \bibinfo {author} {\bibfnamefont {S.~D.~H.}\ \bibnamefont {Hsu}},
  \bibinfo {author} {\bibfnamefont {T.~W.}\ \bibnamefont {Kephart}}, \bibinfo
  {author} {\bibfnamefont {E.~W.}\ \bibnamefont {Kolb}}, \bibinfo {author}
  {\bibfnamefont {R.}~\bibnamefont {Watkins}},\ and\ \bibinfo {author}
  {\bibfnamefont {L.~M.}\ \bibnamefont {Widrow}},\ }\bibfield  {title}
  {\bibinfo {title} {{Solutions to the strong CP problem in a world with
  gravity}},\ }\href {https://doi.org/10.1016/0370-2693(92)90491-L} {\bibfield
  {journal} {\bibinfo  {journal} {Phys. Lett. B}\ }\textbf {\bibinfo {volume}
  {282}},\ \bibinfo {pages} {132} (\bibinfo {year} {1992})},\ \Eprint
  {https://arxiv.org/abs/hep-ph/9203206} {arXiv:hep-ph/9203206} \BibitemShut
  {NoStop}%
\bibitem [{\citenamefont {Barr}\ and\ \citenamefont
  {Seckel}(1992)}]{Barr:1992qq}%
  \BibitemOpen
  \bibfield  {author} {\bibinfo {author} {\bibfnamefont {S.~M.}\ \bibnamefont
  {Barr}}\ and\ \bibinfo {author} {\bibfnamefont {D.}~\bibnamefont {Seckel}},\
  }\bibfield  {title} {\bibinfo {title} {{Planck scale corrections to axion
  models}},\ }\href {https://doi.org/10.1103/PhysRevD.46.539} {\bibfield
  {journal} {\bibinfo  {journal} {Phys. Rev. D}\ }\textbf {\bibinfo {volume}
  {46}},\ \bibinfo {pages} {539} (\bibinfo {year} {1992})}\BibitemShut
  {NoStop}%
\bibitem [{\citenamefont {Ghigna}\ \emph {et~al.}(1992)\citenamefont {Ghigna},
  \citenamefont {Lusignoli},\ and\ \citenamefont {Roncadelli}}]{Ghigna:1992iv}%
  \BibitemOpen
  \bibfield  {author} {\bibinfo {author} {\bibfnamefont {S.}~\bibnamefont
  {Ghigna}}, \bibinfo {author} {\bibfnamefont {M.}~\bibnamefont {Lusignoli}},\
  and\ \bibinfo {author} {\bibfnamefont {M.}~\bibnamefont {Roncadelli}},\
  }\bibfield  {title} {\bibinfo {title} {{Instability of the invisible
  axion}},\ }\href {https://doi.org/10.1016/0370-2693(92)90019-Z} {\bibfield
  {journal} {\bibinfo  {journal} {Phys. Lett. B}\ }\textbf {\bibinfo {volume}
  {283}},\ \bibinfo {pages} {278} (\bibinfo {year} {1992})}\BibitemShut
  {NoStop}%
\bibitem [{\citenamefont {Dine}(2022)}]{Dine:2022Quality}%
  \BibitemOpen
  \bibfield  {author} {\bibinfo {author} {\bibfnamefont {M.}~\bibnamefont
  {Dine}},\ }\href@noop {} {\bibinfo {title} {{The Problem of Axion Quality: A
  Low Energy Effective Action Perspective}}} (\bibinfo {year} {2022}),\ \Eprint
  {https://arxiv.org/abs/2207.01068} {arXiv:2207.01068 [hep-ph]} \BibitemShut
  {NoStop}%
\bibitem [{\citenamefont {Tye}(1981)}]{Tye:1981HeavyAxion}%
  \BibitemOpen
  \bibfield  {author} {\bibinfo {author} {\bibfnamefont {S.~H.~H.}\
  \bibnamefont {Tye}},\ }\bibfield  {title} {\bibinfo {title} {{A Superstrong
  Force With a Heavy Axion}},\ }\href
  {https://doi.org/10.1103/PhysRevLett.47.1035} {\bibfield  {journal} {\bibinfo
   {journal} {Phys. Rev. Lett.}\ }\textbf {\bibinfo {volume} {47}},\ \bibinfo
  {pages} {1035} (\bibinfo {year} {1981})}\BibitemShut {NoStop}%
\bibitem [{\citenamefont {Holdom}\ and\ \citenamefont
  {Peskin}(1982)}]{Holdom:1982Raising}%
  \BibitemOpen
  \bibfield  {author} {\bibinfo {author} {\bibfnamefont {B.}~\bibnamefont
  {Holdom}}\ and\ \bibinfo {author} {\bibfnamefont {M.~E.}\ \bibnamefont
  {Peskin}},\ }\bibfield  {title} {\bibinfo {title} {{Raising the Axion
  Mass}},\ }\href {https://doi.org/10.1016/0550-3213(82)90228-0} {\bibfield
  {journal} {\bibinfo  {journal} {Nucl. Phys. B}\ }\textbf {\bibinfo {volume}
  {208}},\ \bibinfo {pages} {397} (\bibinfo {year} {1982})}\BibitemShut
  {NoStop}%
\bibitem [{\citenamefont {Rubakov}(1997)}]{Rubakov:1997HeavyAxion}%
  \BibitemOpen
  \bibfield  {author} {\bibinfo {author} {\bibfnamefont {V.~A.}\ \bibnamefont
  {Rubakov}},\ }\bibfield  {title} {\bibinfo {title} {{Grand unification and
  heavy axion}},\ }\href {https://doi.org/10.1134/1.567390} {\bibfield
  {journal} {\bibinfo  {journal} {JETP Lett.}\ }\textbf {\bibinfo {volume}
  {65}},\ \bibinfo {pages} {621} (\bibinfo {year} {1997})},\ \Eprint
  {https://arxiv.org/abs/hep-ph/9703409} {arXiv:hep-ph/9703409} \BibitemShut
  {NoStop}%
\bibitem [{\citenamefont {Fukuda}\ \emph {et~al.}(2015)\citenamefont {Fukuda},
  \citenamefont {Harigaya}, \citenamefont {Ibe},\ and\ \citenamefont
  {Yanagida}}]{Fukuda:2015VisibleAxion}%
  \BibitemOpen
  \bibfield  {author} {\bibinfo {author} {\bibfnamefont {H.}~\bibnamefont
  {Fukuda}}, \bibinfo {author} {\bibfnamefont {K.}~\bibnamefont {Harigaya}},
  \bibinfo {author} {\bibfnamefont {M.}~\bibnamefont {Ibe}},\ and\ \bibinfo
  {author} {\bibfnamefont {T.~T.}\ \bibnamefont {Yanagida}},\ }\bibfield
  {title} {\bibinfo {title} {{Model of visible QCD axion}},\ }\href
  {https://doi.org/10.1103/PhysRevD.92.015021} {\bibfield  {journal} {\bibinfo
  {journal} {Phys. Rev. D}\ }\textbf {\bibinfo {volume} {92}},\ \bibinfo
  {pages} {015021} (\bibinfo {year} {2015})},\ \Eprint
  {https://arxiv.org/abs/1504.06084} {arXiv:1504.06084 [hep-ph]} \BibitemShut
  {NoStop}%
\bibitem [{\citenamefont {Hook}\ \emph {et~al.}(2020)\citenamefont {Hook},
  \citenamefont {Kumar}, \citenamefont {Liu},\ and\ \citenamefont
  {Sundrum}}]{Hook:2020HighQuality}%
  \BibitemOpen
  \bibfield  {author} {\bibinfo {author} {\bibfnamefont {A.}~\bibnamefont
  {Hook}}, \bibinfo {author} {\bibfnamefont {S.}~\bibnamefont {Kumar}},
  \bibinfo {author} {\bibfnamefont {Z.}~\bibnamefont {Liu}},\ and\ \bibinfo
  {author} {\bibfnamefont {R.}~\bibnamefont {Sundrum}},\ }\bibfield  {title}
  {\bibinfo {title} {{High Quality QCD Axion and the LHC}},\ }\href
  {https://doi.org/10.1103/PhysRevLett.124.221801} {\bibfield  {journal}
  {\bibinfo  {journal} {Phys. Rev. Lett.}\ }\textbf {\bibinfo {volume} {124}},\
  \bibinfo {pages} {221801} (\bibinfo {year} {2020})},\ \Eprint
  {https://arxiv.org/abs/1911.12364} {arXiv:1911.12364 [hep-ph]} \BibitemShut
  {NoStop}%
\bibitem [{\citenamefont {Berezhiani}\ \emph {et~al.}(2001)\citenamefont
  {Berezhiani}, \citenamefont {Gianfagna},\ and\ \citenamefont
  {Giannotti}}]{Berezhiani:2001MirrorAxion}%
  \BibitemOpen
  \bibfield  {author} {\bibinfo {author} {\bibfnamefont {Z.}~\bibnamefont
  {Berezhiani}}, \bibinfo {author} {\bibfnamefont {L.}~\bibnamefont
  {Gianfagna}},\ and\ \bibinfo {author} {\bibfnamefont {M.}~\bibnamefont
  {Giannotti}},\ }\bibfield  {title} {\bibinfo {title} {{Strong CP problem and
  mirror world: The Weinberg-Wilczek axion revisited}},\ }\href
  {https://doi.org/10.1016/S0370-2693(00)01392-7} {\bibfield  {journal}
  {\bibinfo  {journal} {Phys. Lett. B}\ }\textbf {\bibinfo {volume} {500}},\
  \bibinfo {pages} {286} (\bibinfo {year} {2001})},\ \Eprint
  {https://arxiv.org/abs/hep-ph/0009290} {arXiv:hep-ph/0009290} \BibitemShut
  {NoStop}%
\bibitem [{\citenamefont {Dunsky}\ \emph {et~al.}(2024)\citenamefont {Dunsky},
  \citenamefont {Hall},\ and\ \citenamefont
  {Harigaya}}]{Dunsky:2024MirrorAxion}%
  \BibitemOpen
  \bibfield  {author} {\bibinfo {author} {\bibfnamefont {D.~I.}\ \bibnamefont
  {Dunsky}}, \bibinfo {author} {\bibfnamefont {L.~J.}\ \bibnamefont {Hall}},\
  and\ \bibinfo {author} {\bibfnamefont {K.}~\bibnamefont {Harigaya}},\
  }\bibfield  {title} {\bibinfo {title} {{A heavy QCD axion and the mirror
  world}},\ }\href {https://doi.org/10.1007/JHEP02(2024)212} {\bibfield
  {journal} {\bibinfo  {journal} {JHEP}\ }\textbf {\bibinfo {volume}
  {2024}}\bibfield  {number} {\bibinfo  {number} { (02)},\ \bibinfo {pages}
  {212}},\ }\Eprint {https://arxiv.org/abs/2302.04274} {arXiv:2302.04274
  [hep-ph]} \BibitemShut {NoStop}%
\bibitem [{\citenamefont {Cacciapaglia}\ \emph
  {et~al.}(2026{\natexlab{a}})\citenamefont {Cacciapaglia}, \citenamefont
  {Cs{\'a}ki},\ and\ \citenamefont {Ma}}]{Cacciapaglia:2026mirror}%
  \BibitemOpen
  \bibfield  {author} {\bibinfo {author} {\bibfnamefont {G.}~\bibnamefont
  {Cacciapaglia}}, \bibinfo {author} {\bibfnamefont {C.}~\bibnamefont
  {Cs{\'a}ki}},\ and\ \bibinfo {author} {\bibfnamefont {T.}~\bibnamefont
  {Ma}},\ }\href@noop {} {\bibinfo {title} {Heavy axion from a confining mirror
  {GUT}}} (\bibinfo {year} {2026}{\natexlab{a}}),\ \Eprint
  {https://arxiv.org/abs/2605.28954} {arXiv:2605.28954 [hep-ph]} \BibitemShut
  {NoStop}%
\bibitem [{\citenamefont {Dimopoulos}(1979)}]{Dimopoulos:1979HeavyAxion}%
  \BibitemOpen
  \bibfield  {author} {\bibinfo {author} {\bibfnamefont {S.}~\bibnamefont
  {Dimopoulos}},\ }\bibfield  {title} {\bibinfo {title} {{A Solution of the
  Strong {CP} Problem in Models With Scalars}},\ }\href
  {https://doi.org/10.1016/0370-2693(79)91233-4} {\bibfield  {journal}
  {\bibinfo  {journal} {Phys. Lett. B}\ }\textbf {\bibinfo {volume} {84}},\
  \bibinfo {pages} {435} (\bibinfo {year} {1979})}\BibitemShut {NoStop}%
\bibitem [{\citenamefont {Gherghetta}\ \emph {et~al.}(2016)\citenamefont
  {Gherghetta}, \citenamefont {Nagata},\ and\ \citenamefont
  {Shifman}}]{Gherghetta:2016EnlargedColor}%
  \BibitemOpen
  \bibfield  {author} {\bibinfo {author} {\bibfnamefont {T.}~\bibnamefont
  {Gherghetta}}, \bibinfo {author} {\bibfnamefont {N.}~\bibnamefont {Nagata}},\
  and\ \bibinfo {author} {\bibfnamefont {M.}~\bibnamefont {Shifman}},\
  }\bibfield  {title} {\bibinfo {title} {{A Visible QCD Axion from an Enlarged
  Color Group}},\ }\href {https://doi.org/10.1103/PhysRevD.93.115010}
  {\bibfield  {journal} {\bibinfo  {journal} {Phys. Rev. D}\ }\textbf {\bibinfo
  {volume} {93}},\ \bibinfo {pages} {115010} (\bibinfo {year} {2016})},\
  \Eprint {https://arxiv.org/abs/1604.01127} {arXiv:1604.01127 [hep-ph]}
  \BibitemShut {NoStop}%
\bibitem [{\citenamefont {Gaillard}\ \emph {et~al.}(2018)\citenamefont
  {Gaillard}, \citenamefont {Gavela}, \citenamefont {Houtz}, \citenamefont
  {Quilez},\ and\ \citenamefont {Del~Rey}}]{Gaillard:2018ColorUnified}%
  \BibitemOpen
  \bibfield  {author} {\bibinfo {author} {\bibfnamefont {M.~K.}\ \bibnamefont
  {Gaillard}}, \bibinfo {author} {\bibfnamefont {M.~B.}\ \bibnamefont
  {Gavela}}, \bibinfo {author} {\bibfnamefont {R.}~\bibnamefont {Houtz}},
  \bibinfo {author} {\bibfnamefont {P.}~\bibnamefont {Quilez}},\ and\ \bibinfo
  {author} {\bibfnamefont {R.}~\bibnamefont {Del~Rey}},\ }\bibfield  {title}
  {\bibinfo {title} {{Color unified dynamical axion}},\ }\href
  {https://doi.org/10.1140/epjc/s10052-018-6396-6} {\bibfield  {journal}
  {\bibinfo  {journal} {Eur. Phys. J. C}\ }\textbf {\bibinfo {volume} {78}},\
  \bibinfo {pages} {972} (\bibinfo {year} {2018})},\ \Eprint
  {https://arxiv.org/abs/1805.06465} {arXiv:1805.06465 [hep-ph]} \BibitemShut
  {NoStop}%
\bibitem [{\citenamefont {Valenti}\ \emph {et~al.}(2022)\citenamefont
  {Valenti}, \citenamefont {Vecchi},\ and\ \citenamefont
  {Xu}}]{Valenti:2022tsc}%
  \BibitemOpen
  \bibfield  {author} {\bibinfo {author} {\bibfnamefont {A.}~\bibnamefont
  {Valenti}}, \bibinfo {author} {\bibfnamefont {L.}~\bibnamefont {Vecchi}},\
  and\ \bibinfo {author} {\bibfnamefont {L.-X.}\ \bibnamefont {Xu}},\
  }\bibfield  {title} {\bibinfo {title} {{Grand Color axion}},\ }\href
  {https://doi.org/10.1007/JHEP10(2022)025} {\bibfield  {journal} {\bibinfo
  {journal} {JHEP}\ }\textbf {\bibinfo {volume} {2022}}\bibfield  {number}
  {\bibinfo  {number} { (10)},\ \bibinfo {pages} {025}},\ }\Eprint
  {https://arxiv.org/abs/2206.04077} {arXiv:2206.04077 [hep-ph]} \BibitemShut
  {NoStop}%
\bibitem [{\citenamefont {Bedi}\ \emph {et~al.}(2025)\citenamefont {Bedi},
  \citenamefont {Gherghetta},\ and\ \citenamefont
  {Harigaya}}]{Bedi:2025MasslessGrandColor}%
  \BibitemOpen
  \bibfield  {author} {\bibinfo {author} {\bibfnamefont {R.}~\bibnamefont
  {Bedi}}, \bibinfo {author} {\bibfnamefont {T.}~\bibnamefont {Gherghetta}},\
  and\ \bibinfo {author} {\bibfnamefont {K.}~\bibnamefont {Harigaya}},\
  }\bibfield  {title} {\bibinfo {title} {{Solving the strong {CP} problem with
  massless grand-color quarks}},\ }\href
  {https://doi.org/10.1007/JHEP02(2025)083} {\bibfield  {journal} {\bibinfo
  {journal} {JHEP}\ }\textbf {\bibinfo {volume} {2025}}\bibfield  {number}
  {\bibinfo  {number} { (02)},\ \bibinfo {pages} {083}},\ }\Eprint
  {https://arxiv.org/abs/2408.11246} {arXiv:2408.11246 [hep-ph]} \BibitemShut
  {NoStop}%
\bibitem [{\citenamefont {Agrawal}\ and\ \citenamefont
  {Howe}(2018)}]{Agrawal:2017ksf}%
  \BibitemOpen
  \bibfield  {author} {\bibinfo {author} {\bibfnamefont {P.}~\bibnamefont
  {Agrawal}}\ and\ \bibinfo {author} {\bibfnamefont {K.}~\bibnamefont {Howe}},\
  }\bibfield  {title} {\bibinfo {title} {{Factoring the Strong CP Problem}},\
  }\href {https://doi.org/10.1007/JHEP12(2018)029} {\bibfield  {journal}
  {\bibinfo  {journal} {JHEP}\ }\textbf {\bibinfo {volume} {2018}}\bibfield
  {number} {\bibinfo  {number} { (12)},\ \bibinfo {pages} {029}},\ }\Eprint
  {https://arxiv.org/abs/1710.04213} {arXiv:1710.04213 [hep-ph]} \BibitemShut
  {NoStop}%
\bibitem [{\citenamefont {Cs{\'a}ki}\ \emph {et~al.}(2020)\citenamefont
  {Cs{\'a}ki}, \citenamefont {Ruhdorfer},\ and\ \citenamefont
  {Shirman}}]{Csaki:2019instanton}%
  \BibitemOpen
  \bibfield  {author} {\bibinfo {author} {\bibfnamefont {C.}~\bibnamefont
  {Cs{\'a}ki}}, \bibinfo {author} {\bibfnamefont {M.}~\bibnamefont
  {Ruhdorfer}},\ and\ \bibinfo {author} {\bibfnamefont {Y.}~\bibnamefont
  {Shirman}},\ }\bibfield  {title} {\bibinfo {title} {{UV Sensitivity of the
  Axion Mass from Instantons in Partially Broken Gauge Groups}},\ }\href
  {https://doi.org/10.1007/JHEP04(2020)031} {\bibfield  {journal} {\bibinfo
  {journal} {JHEP}\ }\textbf {\bibinfo {volume} {2020}}\bibfield  {number}
  {\bibinfo  {number} { (04)},\ \bibinfo {pages} {031}},\ }\Eprint
  {https://arxiv.org/abs/1912.02197} {arXiv:1912.02197 [hep-ph]} \BibitemShut
  {NoStop}%
\bibitem [{\citenamefont {Witten}(1982)}]{Witten:1982fp}%
  \BibitemOpen
  \bibfield  {author} {\bibinfo {author} {\bibfnamefont {E.}~\bibnamefont
  {Witten}},\ }\bibfield  {title} {\bibinfo {title} {{An SU(2) Anomaly}},\
  }\href {https://doi.org/10.1016/0370-2693(82)90728-6} {\bibfield  {journal}
  {\bibinfo  {journal} {Phys. Lett. B}\ }\textbf {\bibinfo {volume} {117}},\
  \bibinfo {pages} {324} (\bibinfo {year} {1982})}\BibitemShut {NoStop}%
\bibitem [{\citenamefont {Zhang}\ and\ \citenamefont
  {Okubo}(1988)}]{Zhang:1988Global}%
  \BibitemOpen
  \bibfield  {author} {\bibinfo {author} {\bibfnamefont {H.}~\bibnamefont
  {Zhang}}\ and\ \bibinfo {author} {\bibfnamefont {S.}~\bibnamefont {Okubo}},\
  }\bibfield  {title} {\bibinfo {title} {{Global gauge anomalies for simple Lie
  algebras}},\ }\href {https://doi.org/10.1103/PhysRevD.37.2946} {\bibfield
  {journal} {\bibinfo  {journal} {Phys. Rev. D}\ }\textbf {\bibinfo {volume}
  {37}},\ \bibinfo {pages} {2946} (\bibinfo {year} {1988})}\BibitemShut
  {NoStop}%
\bibitem [{\citenamefont {Kosower}(1984)}]{KOSOWER1984215}%
  \BibitemOpen
  \bibfield  {author} {\bibinfo {author} {\bibfnamefont {D.~A.}\ \bibnamefont
  {Kosower}},\ }\bibfield  {title} {\bibinfo {title} {Symmetry-breaking
  patterns in pseudoreal and real gauge theories},\ }\href
  {https://doi.org/10.1016/0370-2693(84)91806-9} {\bibfield  {journal}
  {\bibinfo  {journal} {Phys. Lett. B}\ }\textbf {\bibinfo {volume} {144}},\
  \bibinfo {pages} {215} (\bibinfo {year} {1984})}\BibitemShut {NoStop}%
\bibitem [{\citenamefont {Peskin}(1980)}]{Peskin:1980gc}%
  \BibitemOpen
  \bibfield  {author} {\bibinfo {author} {\bibfnamefont {M.~E.}\ \bibnamefont
  {Peskin}},\ }\bibfield  {title} {\bibinfo {title} {{The Alignment of the
  Vacuum in Theories of Technicolor}},\ }\href
  {https://doi.org/10.1016/0550-3213(80)90051-6} {\bibfield  {journal}
  {\bibinfo  {journal} {Nucl. Phys. B}\ }\textbf {\bibinfo {volume} {175}},\
  \bibinfo {pages} {197} (\bibinfo {year} {1980})}\BibitemShut {NoStop}%
\bibitem [{\citenamefont {Preskill}(1981)}]{Preskill:1981Alignment}%
  \BibitemOpen
  \bibfield  {author} {\bibinfo {author} {\bibfnamefont {J.}~\bibnamefont
  {Preskill}},\ }\bibfield  {title} {\bibinfo {title} {{Subgroup Alignment in
  Hypercolor Theories}},\ }\href {https://doi.org/10.1016/0550-3213(81)90265-0}
  {\bibfield  {journal} {\bibinfo  {journal} {Nucl. Phys. B}\ }\textbf
  {\bibinfo {volume} {177}},\ \bibinfo {pages} {21} (\bibinfo {year}
  {1981})}\BibitemShut {NoStop}%
\bibitem [{\citenamefont {Barbieri}\ and\ \citenamefont
  {Giudice}(1988)}]{Barbieri:1988Sensitivity}%
  \BibitemOpen
  \bibfield  {author} {\bibinfo {author} {\bibfnamefont {R.}~\bibnamefont
  {Barbieri}}\ and\ \bibinfo {author} {\bibfnamefont {G.~F.}\ \bibnamefont
  {Giudice}},\ }\bibfield  {title} {\bibinfo {title} {Upper bounds on
  supersymmetric particle masses},\ }\href
  {https://doi.org/10.1016/0550-3213(88)90171-X} {\bibfield  {journal}
  {\bibinfo  {journal} {Nucl. Phys. B}\ }\textbf {\bibinfo {volume} {306}},\
  \bibinfo {pages} {63} (\bibinfo {year} {1988})}\BibitemShut {NoStop}%
\bibitem [{\citenamefont {Kolda}\ and\ \citenamefont
  {Murayama}(2000)}]{Kolda:2000Higgs}%
  \BibitemOpen
  \bibfield  {author} {\bibinfo {author} {\bibfnamefont {C.}~\bibnamefont
  {Kolda}}\ and\ \bibinfo {author} {\bibfnamefont {H.}~\bibnamefont
  {Murayama}},\ }\bibfield  {title} {\bibinfo {title} {The {Higgs} mass and new
  physics scales in the minimal standard model},\ }\href
  {https://doi.org/10.1088/1126-6708/2000/07/035} {\bibfield  {journal}
  {\bibinfo  {journal} {JHEP}\ }\textbf {\bibinfo {volume} {2000}}\bibfield
  {number} {\bibinfo  {number} { (07)},\ \bibinfo {pages} {035}},\ }\Eprint
  {https://arxiv.org/abs/hep-ph/0003170} {arXiv:hep-ph/0003170} \BibitemShut
  {NoStop}%
\bibitem [{\citenamefont {Papucci}\ \emph {et~al.}(2012)\citenamefont
  {Papucci}, \citenamefont {Ruderman},\ and\ \citenamefont
  {Weiler}}]{Papucci:2011NaturalSUSY}%
  \BibitemOpen
  \bibfield  {author} {\bibinfo {author} {\bibfnamefont {M.}~\bibnamefont
  {Papucci}}, \bibinfo {author} {\bibfnamefont {J.~T.}\ \bibnamefont
  {Ruderman}},\ and\ \bibinfo {author} {\bibfnamefont {A.}~\bibnamefont
  {Weiler}},\ }\bibfield  {title} {\bibinfo {title} {Natural {SUSY} endures},\
  }\href {https://doi.org/10.1007/JHEP09(2012)035} {\bibfield  {journal}
  {\bibinfo  {journal} {JHEP}\ }\textbf {\bibinfo {volume} {2012}}\bibfield
  {number} {\bibinfo  {number} { (09)},\ \bibinfo {pages} {035}},\ }\Eprint
  {https://arxiv.org/abs/1110.6926} {arXiv:1110.6926 [hep-ph]} \BibitemShut
  {NoStop}%
\bibitem [{\citenamefont {Cacciapaglia}\ \emph
  {et~al.}(2026{\natexlab{b}})\citenamefont {Cacciapaglia}, \citenamefont
  {di~Risi}, \citenamefont {Jiang}, \citenamefont {Lin},\ and\ \citenamefont
  {Ma}}]{Cacciapaglia:HCCompanion}%
  \BibitemOpen
  \bibfield  {author} {\bibinfo {author} {\bibfnamefont {G.}~\bibnamefont
  {Cacciapaglia}}, \bibinfo {author} {\bibfnamefont {V.}~\bibnamefont
  {di~Risi}}, \bibinfo {author} {\bibfnamefont {X.-H.}\ \bibnamefont {Jiang}},
  \bibinfo {author} {\bibfnamefont {D.}~\bibnamefont {Lin}},\ and\ \bibinfo
  {author} {\bibfnamefont {T.}~\bibnamefont {Ma}},\ }\bibfield  {title}
  {\bibinfo {title} {{More Natural Heavy Axion from Enlarged Color}}} (\bibinfo
  {year} {2026}{\natexlab{b}}),\ \bibinfo {note} {companion paper on axion and
  {Goldstone} phenomenology, submitted concurrently to {arXiv}}\BibitemShut
  {NoStop}%
\bibitem [{\citenamefont {Takahashi}\ \emph {et~al.}(2026)\citenamefont
  {Takahashi} \emph {et~al.}}]{ParticleDataGroup:2026mpi}%
  \BibitemOpen
  \bibfield  {author} {\bibinfo {author} {\bibfnamefont {F.}~\bibnamefont
  {Takahashi}} \emph {et~al.} (\bibinfo {collaboration} {Particle Data
  Group}),\ }\bibfield  {title} {\bibinfo {title} {{Review of Particle
  Physics}},\ }\href {https://doi.org/10.1142/S0217751X26300115} {\bibfield
  {journal} {\bibinfo  {journal} {Int. J. Mod. Phys. A}\ }\textbf {\bibinfo
  {volume} {41}},\ \bibinfo {pages} {2630011} (\bibinfo {year}
  {2026})}\BibitemShut {NoStop}%
\bibitem [{\citenamefont {Fujikawa}(1979)}]{Fujikawa:1979ay}%
  \BibitemOpen
  \bibfield  {author} {\bibinfo {author} {\bibfnamefont {K.}~\bibnamefont
  {Fujikawa}},\ }\bibfield  {title} {\bibinfo {title} {{Path Integral Measure
  for Gauge Invariant Fermion Theories}},\ }\href
  {https://doi.org/10.1103/PhysRevLett.42.1195} {\bibfield  {journal} {\bibinfo
   {journal} {Phys. Rev. Lett.}\ }\textbf {\bibinfo {volume} {42}},\ \bibinfo
  {pages} {1195} (\bibinfo {year} {1979})}\BibitemShut {NoStop}%
\bibitem [{\citenamefont {'t~Hooft}(1976)}]{tHooft:1976snw}%
  \BibitemOpen
  \bibfield  {author} {\bibinfo {author} {\bibfnamefont {G.}~\bibnamefont
  {'t~Hooft}},\ }\bibfield  {title} {\bibinfo {title} {{Computation of the
  Quantum Effects Due to a Four-Dimensional Pseudoparticle}},\ }\href
  {https://doi.org/10.1103/PhysRevD.14.3432} {\bibfield  {journal} {\bibinfo
  {journal} {Phys. Rev. D}\ }\textbf {\bibinfo {volume} {14}},\ \bibinfo
  {pages} {3432} (\bibinfo {year} {1976})},\ \bibinfo {note} {[Erratum:
  Phys.Rev.D 18, 2199 (1978)]}\BibitemShut {NoStop}%
\bibitem [{\citenamefont {Ellis}\ and\ \citenamefont
  {Gaillard}(1979)}]{EllisGaillard1979}%
  \BibitemOpen
  \bibfield  {author} {\bibinfo {author} {\bibfnamefont {J.}~\bibnamefont
  {Ellis}}\ and\ \bibinfo {author} {\bibfnamefont {M.~K.}\ \bibnamefont
  {Gaillard}},\ }\bibfield  {title} {\bibinfo {title} {Strong and weak {CP}
  violation},\ }\href {https://doi.org/10.1016/0550-3213(79)90297-9} {\bibfield
   {journal} {\bibinfo  {journal} {Nucl. Phys. B}\ }\textbf {\bibinfo {volume}
  {150}},\ \bibinfo {pages} {141} (\bibinfo {year} {1979})}\BibitemShut
  {NoStop}%
\bibitem [{\citenamefont {Khriplovich}\ and\ \citenamefont
  {Vainshtein}(1994)}]{KhriplovichVainshtein1994}%
  \BibitemOpen
  \bibfield  {author} {\bibinfo {author} {\bibfnamefont {I.~B.}\ \bibnamefont
  {Khriplovich}}\ and\ \bibinfo {author} {\bibfnamefont {A.~I.}\ \bibnamefont
  {Vainshtein}},\ }\bibfield  {title} {\bibinfo {title} {Infinite
  renormalization of the $\theta$-term and the jarlskog invariant for {CP}
  violation},\ }\href {https://doi.org/10.1016/0550-3213(94)90419-7} {\bibfield
   {journal} {\bibinfo  {journal} {Nucl. Phys. B}\ }\textbf {\bibinfo {volume}
  {414}},\ \bibinfo {pages} {27} (\bibinfo {year} {1994})},\ \Eprint
  {https://arxiv.org/abs/hep-ph/9308334} {arXiv:hep-ph/9308334} \BibitemShut
  {NoStop}%
\bibitem [{\citenamefont {Valenti}\ and\ \citenamefont
  {Vecchi}(2021)}]{ValentiVecchi2021}%
  \BibitemOpen
  \bibfield  {author} {\bibinfo {author} {\bibfnamefont {A.}~\bibnamefont
  {Valenti}}\ and\ \bibinfo {author} {\bibfnamefont {L.}~\bibnamefont
  {Vecchi}},\ }\bibfield  {title} {\bibinfo {title} {The {CKM} phase and
  {$\bar{\theta}$} in {Nelson--Barr} models},\ }\href
  {https://doi.org/10.1007/JHEP07(2021)203} {\bibfield  {journal} {\bibinfo
  {journal} {JHEP}\ }\textbf {\bibinfo {volume} {2021}}\bibfield  {number}
  {\bibinfo  {number} { (07)},\ \bibinfo {pages} {203}},\ }\Eprint
  {https://arxiv.org/abs/2105.09122} {arXiv:2105.09122 [hep-ph]} \BibitemShut
  {NoStop}%
\bibitem [{\citenamefont {Jarlskog}(1985)}]{Jarlskog:1985Invariant}%
  \BibitemOpen
  \bibfield  {author} {\bibinfo {author} {\bibfnamefont {C.}~\bibnamefont
  {Jarlskog}},\ }\bibfield  {title} {\bibinfo {title} {{Commutator of the Quark
  Mass Matrices in the Standard Electroweak Model and a Measure of Maximal CP
  Nonconservation}},\ }\href {https://doi.org/10.1103/PhysRevLett.55.1039}
  {\bibfield  {journal} {\bibinfo  {journal} {Phys. Rev. Lett.}\ }\textbf
  {\bibinfo {volume} {55}},\ \bibinfo {pages} {1039} (\bibinfo {year}
  {1985})}\BibitemShut {NoStop}%
\bibitem [{\citenamefont {O'Hare}(2020)}]{OHare:AxionLimits}%
  \BibitemOpen
  \bibfield  {author} {\bibinfo {author} {\bibfnamefont {C.}~\bibnamefont
  {O'Hare}},\ }\href {https://doi.org/10.5281/zenodo.3932430} {\bibinfo {title}
  {{cajohare/AxionLimits: AxionLimits}}},\ \bibinfo {howpublished}
  {\url{https://cajohare.github.io/AxionLimits/}} (\bibinfo {year}
  {2020})\BibitemShut {NoStop}%
\bibitem [{\citenamefont {Flynn}\ and\ \citenamefont
  {Randall}(1987)}]{Flynn:1987SmallInstantons}%
  \BibitemOpen
  \bibfield  {author} {\bibinfo {author} {\bibfnamefont {J.~M.}\ \bibnamefont
  {Flynn}}\ and\ \bibinfo {author} {\bibfnamefont {L.}~\bibnamefont
  {Randall}},\ }\bibfield  {title} {\bibinfo {title} {{A Computation of the
  Small Instanton Contribution to the Axion Potential}},\ }\href
  {https://doi.org/10.1016/0550-3213(87)90089-7} {\bibfield  {journal}
  {\bibinfo  {journal} {Nucl. Phys. B}\ }\textbf {\bibinfo {volume} {293}},\
  \bibinfo {pages} {731} (\bibinfo {year} {1987})}\BibitemShut {NoStop}%
\bibitem [{\citenamefont {Cs{\'a}ki}\ \emph {et~al.}(2024)\citenamefont
  {Cs{\'a}ki}, \citenamefont {D'Agnolo}, \citenamefont {Kuflik},\ and\
  \citenamefont {Ruhdorfer}}]{Csaki:2023ziz}%
  \BibitemOpen
  \bibfield  {author} {\bibinfo {author} {\bibfnamefont {C.}~\bibnamefont
  {Cs{\'a}ki}}, \bibinfo {author} {\bibfnamefont {R.~T.}\ \bibnamefont
  {D'Agnolo}}, \bibinfo {author} {\bibfnamefont {E.}~\bibnamefont {Kuflik}},\
  and\ \bibinfo {author} {\bibfnamefont {M.}~\bibnamefont {Ruhdorfer}},\
  }\bibfield  {title} {\bibinfo {title} {{Instanton NDA and applications to
  axion models}},\ }\href {https://doi.org/10.1007/JHEP04(2024)074} {\bibfield
  {journal} {\bibinfo  {journal} {JHEP}\ }\textbf {\bibinfo {volume}
  {2024}}\bibfield  {number} {\bibinfo  {number} { (04)},\ \bibinfo {pages}
  {074}},\ }\Eprint {https://arxiv.org/abs/2311.09285} {arXiv:2311.09285
  [hep-ph]} \BibitemShut {NoStop}%
\bibitem [{\citenamefont {Porras-Bedmar}\ \emph {et~al.}(2024)\citenamefont
  {Porras-Bedmar}, \citenamefont {Meyer},\ and\ \citenamefont
  {Horns}}]{PorrasBedmar:2024CosmicBackground}%
  \BibitemOpen
  \bibfield  {author} {\bibinfo {author} {\bibfnamefont {S.}~\bibnamefont
  {Porras-Bedmar}}, \bibinfo {author} {\bibfnamefont {M.}~\bibnamefont
  {Meyer}},\ and\ \bibinfo {author} {\bibfnamefont {D.}~\bibnamefont {Horns}},\
  }\bibfield  {title} {\bibinfo {title} {{Novel bounds on decaying axionlike
  particle dark matter from the cosmic background}},\ }\href
  {https://doi.org/10.1103/PhysRevD.110.103501} {\bibfield  {journal} {\bibinfo
   {journal} {Phys. Rev. D}\ }\textbf {\bibinfo {volume} {110}},\ \bibinfo
  {pages} {103501} (\bibinfo {year} {2024})},\ \Eprint
  {https://arxiv.org/abs/2407.10618} {arXiv:2407.10618 [astro-ph.CO]}
  \BibitemShut {NoStop}%
\bibitem [{\citenamefont {Langhoff}\ \emph {et~al.}(2022)\citenamefont
  {Langhoff}, \citenamefont {Outmezguine},\ and\ \citenamefont
  {Rodd}}]{Langhoff:2022bij}%
  \BibitemOpen
  \bibfield  {author} {\bibinfo {author} {\bibfnamefont {K.}~\bibnamefont
  {Langhoff}}, \bibinfo {author} {\bibfnamefont {N.~J.}\ \bibnamefont
  {Outmezguine}},\ and\ \bibinfo {author} {\bibfnamefont {N.~L.}\ \bibnamefont
  {Rodd}},\ }\bibfield  {title} {\bibinfo {title} {{Irreducible Axion
  Background}},\ }\href {https://doi.org/10.1103/PhysRevLett.129.241101}
  {\bibfield  {journal} {\bibinfo  {journal} {Phys. Rev. Lett.}\ }\textbf
  {\bibinfo {volume} {129}},\ \bibinfo {pages} {241101} (\bibinfo {year}
  {2022})},\ \Eprint {https://arxiv.org/abs/2209.06216} {arXiv:2209.06216
  [hep-ph]} \BibitemShut {NoStop}%
\bibitem [{\citenamefont {M{\"u}ller}\ \emph {et~al.}(2023)\citenamefont
  {M{\"u}ller}, \citenamefont {Calore}, \citenamefont {Carenza}, \citenamefont
  {Eckner},\ and\ \citenamefont {Marsh}}]{Muller:2023SNDecay}%
  \BibitemOpen
  \bibfield  {author} {\bibinfo {author} {\bibfnamefont {E.}~\bibnamefont
  {M{\"u}ller}}, \bibinfo {author} {\bibfnamefont {F.}~\bibnamefont {Calore}},
  \bibinfo {author} {\bibfnamefont {P.}~\bibnamefont {Carenza}}, \bibinfo
  {author} {\bibfnamefont {C.}~\bibnamefont {Eckner}},\ and\ \bibinfo {author}
  {\bibfnamefont {M.~C.~D.}\ \bibnamefont {Marsh}},\ }\bibfield  {title}
  {\bibinfo {title} {{Investigating the gamma-ray burst from decaying MeV-scale
  axion-like particles produced in supernova explosions}},\ }\href
  {https://doi.org/10.1088/1475-7516/2023/07/056} {\bibfield  {journal}
  {\bibinfo  {journal} {JCAP}\ }\textbf {\bibinfo {volume} {2023}}\bibfield
  {number} {\bibinfo  {number} { (07)},\ \bibinfo {pages} {056}},\ }\Eprint
  {https://arxiv.org/abs/2304.01060} {arXiv:2304.01060 [astro-ph.HE]}
  \BibitemShut {NoStop}%
\end{thebibliography}%
\end{document}